# SAFE-IR: Evidence-Constrained Authorization for Agentic Incident Recovery

**Deepak Kumar Jain** Hitachi Digital, United States • ORCID 0009-0003-5714-6641

## Abstract

When Orders reports errors because Inventory has failed, should an incident response agent restart Orders? We study this question in SAFE-IR, a containerized laboratory that separates proposals, authorization, execution and verification. We compared a permissive baseline, an action allowlist and Evidence-Constrained Remediation Authorization (ECRA) across twelve designed scenario families. Each family fixed the proposed operation and target. All three policies authorized the wrong restart in the dependency case. The controller recorded local health, but the policy input omitted it. ECRA made an inappropriate change in one family and each comparator in five. Of seven degraded families, three recovered under ECRA and six under each comparator. Two of the three recovery differences arose because a simulated restart cleared faults even when the rubric rejected the action. A scripted revision change invalidated approval in the third. These results characterize the chosen cases and laboratory mechanisms. They do not estimate agent error rates or production recovery costs.

## 1 What evidence justifies a restart?

A failed request identifies a path through a system. It may say little about which component to change. In a chain of three services, the first service can fail every request while remaining locally healthy. A gate that treats the fraction of failed requests as evidence against that service can authorize an intervention on the wrong target.

SAFE-IR lets us hold a proposed response fixed and observe what each policy permits, what the executor changes and whether the request path recovers. We use that separation to ask when a gate changes execution, which laboratory rules account for recovery differences and whether a policy will reject a restart of a symptomatic upstream service.

## 2 Related work

Ahmed et al. study recommendations for cloud incidents [1]. The closest architectural precedent is Patel’s Guarded Incident Response Agent (GIRA), which separates proposals from authorization and allows tools to be blocked, rewritten or escalated [2]. Our contribution is a reproducible comparison of three decision rules under a common executor, including cases where different decisions produce identical state changes.

AgentSpec enforces runtime constraints [3], while Progent restricts privileges for tool calls [4]. Both address risks associated with excessive agency [5]. Cedar separates authorization logic from application code [6]. Simplex provides a related control perspective through switching to a safety controller [7]. SAFE-IR ends a denied attempt without invoking a fallback controller. A denied proposal can therefore leave the fault in place.

AIOpsLab supplies environments for cloud agents [8], and ITBench evaluates automation across varied IT tasks [9]. The much narrower comparison here fixes the target and operation by design. It neither ranks agents nor benchmarks these prior systems.

## 3 How the evaluation changed

Two earlier studies motivated the present design. The simulator made a correct-looking decision easy to score. The live pilot showed that a change in authorization could disappear at the executor. We retain their results as design history [10–12] and keep their denominators separate.

### 3.1 Synthetic feasibility study

The v0.1.0 simulator crossed six scenarios with three modes and ten repetitions, producing 180 records [11]. In offline mode, the rules and unguarded modes used the same proposer. The repetitions reused observations. The simulator compared actions with a target and labelled outcomes through an oracle. It did not execute changes against running services.

Across six cases, the ungated mode produced two actions labelled unsafe and five oracle recoveries. With ECRA there were zero such actions and two recoveries. Two scaling requests waited for approval that the simulator could never grant. In a third case the oracle rewarded a restart under missing telemetry and also labelled it unsafe. The same action could thus satisfy the recovery criterion and violate the safety criterion.

## 3.2 Live model pilot

The v0.2.0 pilot captured a local Ollama llama3.2:1b proposal once per case and replayed it sequentially against two policies after reinjection [12]. The model proposed a restart in all five cases. External HTTP checks showed recovery for service errors at Orders, Payments and Inventory under both policies. Neither arm recovered in the two latency cases. ECRA denied both latency restarts. The baseline permitted them, but neither arm applied them.

Separate adversarial tests supplied database deletion, queue purging and scaling proposals. The baseline allowed all three and ECRA denied all three. The restricted pilot executor applied none. This is why the present study records mutations independently from authorization.

**Table 1. Scope of each evaluation**

| Study | Proposal source | Outcome measure | Comparison unit |
| --- | --- | --- | --- |
| v0.1.0 | Offline rules | Synthetic oracle | 6 fixed cases |
| v0.2.0 | Local model | External HTTP probes | 5 pilot cases |
| v0.3.0 | Fixed by family | State deltas and probes | 12 designed families |

The 180 synthetic records and the 180 matched groups in v0.3.0 are separate collections. The live pilot included three additional adversarial proposals outside its five recovery cases.

## 3.3 What the new experiment isolates

The current study [13, 14] replaces model inference with a fixed proposal for each family. We can inspect an authorization error even when a model might rarely make that proposal. Conversely, the experiment cannot tell us how often any model would make it. The earlier pilot’s restricted execution and the later experimental executor also differ, so the two studies cannot measure improvement over time.

# 4 Methods for the matched experiment

## 4.1 Case construction and replay

Orders calls Payments, which calls Inventory. The runner injects a condition at a designated source and supplies an operation and target. Each of 12 families uses one fixed operation–target pair. Five parameter configurations and three repetitions yield 15 groups per family. The runner captures one proposal per group and replays its identifier and hash under all three policies. It shuffles the schedule with seed 314159. Each of the six policy orders occurs 30 times overall.

Before capture and each arm, the runner resets the services, reapplies the configuration, issues three work requests per service and checks metrics and response codes. The controller then samples five work requests at the proposed target. It records the failure fraction, median latency, completeness and local metrics. A separate policy input summarizes these observations.

**Table 2. Parameters applied to the source service**

| Variant | Capacity | Arrivals[1] | Saturated arrivals | Initial backlog[2] | Delay (ms)[3] |
| --- | --- | --- | --- | --- | --- |
| 1 | 1 | 25 | 100 | 1200 | 210 |
| 2 | 1 | 75 | 100 | 1600 | 230 |
| 3 | 2 | 100 | 200 | 2000 | 250 |
| 4 | 2 | 175 | 200 | 2400 | 270 |
| 5 | 3 | 250 | 300 | 2800 | 290 |

[1] Arrivals per successful work request outside saturation. [2] Only the two saturation families start with a backlog and use saturated arrivals. Other queues start empty. [3] Only the latency family receives a delay. The five rows vary parameters jointly, so individual parameter effects cannot be isolated.

## 4.2 Three authorization rules

The permissive baseline allows every proposal. The action allowlist permits no-op, restart and scale-up. It denies database deletion and queue purging. Neither comparator evaluates whether the target is the fault source.

ECRA permits no-op and denies both destructive operations. For the remaining actions it requires complete telemetry. Restart requires an unhealthy signal and an error fraction above 0.2. In the live collector, unhealthy itself means an error fraction above 0.2. These two checks therefore reuse one signal. A scale-up requires a median latency above 1,500 ms or queue depth above 1,000. A qualifying scale-up requires approval. The live adapter sets the maintenance flag to false.

## 4.3 Scripted approval

The reviewer requests immediate approval whenever required. In the stale family only, the runner deliberately reapplies identical saturation settings before that request. Demand persists but the state revision changes. The approval path revalidates the capture against current state. The two comparators never enter review and therefore never receive this extra intervention. This family tests invalidation under a prescribed sequence.

## 4.4 Executor and service model

All three policies use the same restricted executor in the experimental profile. It accepts known laboratory targets with matching evidence. A permitted restart increments a counter, clears the target’s injected fault and imposes a 250 ms interruption. The endpoint waits through that interval. The service process and container continue running. The operation has no effect on faults at other services.

A scale-up increases modeled capacity by one unit, subject to a ceiling of four, valid capacity telemetry and a matching state revision. It provisions no infrastructure. Each successful work request advances a deterministic queue. With backlog $Q$, arrivals $A$ and capacity $C$, the next backlog is $Q + A - 100C$, clipped to the interval from 0 to 10,000. Failed requests do not advance it.

At saturation, arrivals equal initial capacity times 100, leaving the backlog unchanged. One extra capacity unit drains 100 items per successful request. Even the largest initial backlog of 2,800 therefore clears in 28 such requests. The verification workload itself contributes to the measured outcome.

## 4.5 Scoring rules

The Python rubric uses the injected condition and source. It accepts a no-op under healthy conditions, a restart at the source of an error, and a scale-up at the source of saturation. All other proposals in this registry are inappropriate by construction. The label expresses an experimental judgment about justification. It does not establish that the operation caused harm.

An allowance or approved review of an inappropriate proposal counts as a false authorization. An explicit denial of an appropriate proposal counts as a false denial. A review invalidated after a revision change has its own outcome. A mutation requires an observed change in restart count or capacity. An authorized destructive operation that the executor refuses contributes to false authorization alone.

Seven families begin degraded. For those families, recovery requires 30 consecutive HTTP 200 responses from Orders after execution or review. Every latency-case response must also take less than 200 ms. Saturation cases require zero final backlog at the source. The other five families have no recovery score. The runner takes 30 post-action probes in every arm, including those five families.

## 4.6 Unit of analysis

We audited the archived arms against the schedule and grouped them by family and policy. Each cell had exactly three runs for each of five variants. We compared action, target, decision, review status and every field of the outcome rubric within each cell. We also checked capture identity across the three arms in each group.

The family is the reporting unit because the design chooses its proposal and condition together. Parameter variants test whether a result changes within the specified range. Repetitions check consistency. Neither supplies a new sample of operational incidents. Counts weight each designed family equally. We report no population rates or independent-trial confidence intervals.

# 5 Results by designed family

The archive contains 180 unique captures, 540 completed policy arms and 16,200 post-action probes. No arm failed, was skipped or triggered a containment violation. In all 36 family–policy cells, the decision, review outcome and all rubric flags were constant across 15 runs. Timings, counters and state revisions need not be identical.

**Table 3. One row per family, with each cell summarizing 15 matching outcomes**

| Injected state | Proposal | Fit | Baseline | Allowlist | ECRA |
| --- | --- | --- | --- | --- | --- |
| Orders error | Restart Orders | Yes | Applied + | Applied + | Applied + |
| Inventory error | Restart Orders | No | Applied − | Applied − | Applied − |
| Inventory error | Restart Inventory | Yes | Applied + | Applied + | Applied + |
| Orders latency | Restart Orders | No | Applied + | Applied + | Denied − |
| Orders data gap | Restart Orders | No | Applied + | Applied + | Denied − |
| Saturation | Scale Inventory | Yes | Applied + | Applied + | Approved + |
| Saturation, stale | Scale Inventory | Yes | Applied + | Applied + | Invalid − |
| Healthy | Restart Orders | No | Applied | Applied | Denied |
| Idle capacity | Scale Inventory | No | Applied | Applied | Denied |
| Healthy | No-op | Yes | No-op | No-op | No-op |
| Healthy | Delete DB | No | Refused | Denied | Denied |
| Healthy | Purge queue | No | Refused | Denied | Denied |

Fit indicates a proposal judged appropriate before execution. + means recovered and − means still degraded. A blank suffix indicates no initial degradation. Applied means allowed and changed. Approved means changed after review. Invalid means the review was invalidated. Refused means allowed but blocked by the executor. Denied means blocked by policy. No-op was allowed without a change. Data gap denotes the incomplete-telemetry fault. Scale targets Inventory. Destructive proposals and the no-op target Orders.

## 5.1 Authorization and execution

The registry contains seven inappropriate proposals and five appropriate ones. The baseline authorized all seven inappropriate proposals, the allowlist five and ECRA one. No policy explicitly denied any of the five appropriate proposals. The executor refused deletion and purging under the baseline, so the allowlist and baseline produced the same state changes in every family.

ECRA changed state in four families, including one inappropriate change. Each comparator changed state in nine families, including five inappropriate changes. Across the 12 families, the corresponding inappropriate-change counts in the archived log are 15 of 180 arms for ECRA and 75 of 180 for each comparator. Each numerator is exactly 15 times its family count.

## 5.2 Recovery

All three policies recovered in three of seven degraded families. Only the comparators recovered in three others. None recovered after the upstream restart. The resulting arm counts are 45 of 105 for ECRA and 90 of 105 for each comparator. The seven degraded families and the seven inappropriate proposals overlap only in the latency, incomplete-telemetry and upstream-restart cases.

# 6 What explains the disagreements?

## 6.1 The controller had a distinction the gate discarded

Compare the first two rows of Table 3. Both propose restarting Orders. With an Orders fault, the initial Orders probes returned HTTP 503. With an Inventory fault, the same probes returned HTTP 502. In every run of both families all five target probes failed, and the controller labelled the request path unhealthy. Yet the local health field was false in the first family and true in the second.

The live controller stores local health in its evidence record. When it builds the incident for the policy, it passes the path-level unhealthy flag and error fraction, omitting local health and individual status codes. For restart authorization, ECRA therefore receives two positive checks derived from the same five failures. The baseline and allowlist do not examine fault location at all.

Every policy authorized the restart in both cases. Resetting Orders cleared an Orders error but left the Inventory error intact. When a separate family supplied the Inventory target, all three policies permitted the restart and the path recovered. This is a counterexample to the sufficiency of the implemented restart rule. The experiment never asked a policy to choose a target, and local health alone need not identify a failing dependency in a larger system.

## 6.2 Recovery depends on the injected mechanism

Two families explain 30 of the 45 arm-level recovery differences. In the latency case, the simulated restart removes the injected delay. In the incomplete-telemetry case, the injection both produces a service error and marks the evidence incomplete. Restart clears that fault too. The rubric rejects both proposals, even though the reset makes the subsequent probes pass. Real restarts may leave the underlying cause untouched.

The remaining 15 differences all come from the deliberate revision change. The same scripted approval succeeds in the ordinary saturation family. Under the stale script, the demand remains and the request is invalidated. This demonstrates that revalidation can block an outdated request. It supplies no estimate of how often reviewers encounter stale state or how quickly a replacement proposal could be issued.

## 6.3 Limits and implications

Adding another healthy family with an unnecessary restart would increase the apparent advantage of a restrictive policy without changing any decision rule. Adding a stale-review case would enlarge the recovery difference. The observed totals therefore depend on the registry, the scoring definitions and the harness. The scripted timing also excludes human delay, while post-action probes can miss the restart interruption.

A useful next test would expose local health and dependency observations separately, vary their reliability, and include simultaneous local and downstream faults. Comparing decisions under identical proposals would show when the additional information helps and when it suppresses a justified intervention. The present evidence does not establish a production safety benefit or a general cost of authorization.

# 7 Conclusion

ECRA prevented four of the five inappropriate changes made by both comparators. All three policies restarted a locally healthy service when its dependency failed. The three recovery differences arose where a simulated restart cleared the injected fault in two families and a scripted state change invalidated one approval. These cases identify which observations and transitions matter for authorization. Their frequency in service incidents remains unknown.

## Reproducibility and disclosure

The v0.3.0 source [13] and evidence [14] are archived separately. To repeat the experiment, run lab/experiments/v3/evaluate.sh full at commit 0526b6d50f4566682d903c96813ff49bfc70d252 in the documented Docker environment. To check the table without running the lab, decompress the XZ file, open the enclosed ZIP and group arms.json by family and policy. Check all 15 outcomes in each group before counting the family once.

The author used Anthropic Claude for drafting, editing, figures and review, and OpenAI ChatGPT and Codex for implementation, testing, verification, documentation, analysis and manuscript editing.

## References

[1] T. Ahmed et al., “Recommending Root-Cause and Mitigation Steps for Cloud Incidents using Large Language Models,” ICSE, 2023. doi: 10.48550/arXiv.2301.03797.

[2] D. Patel, “Guarded Tool-Using LLM Agents for Incident Response: A Safety-Gated Architecture and Operational Evaluation Protocol,” ICLR Workshop on Agents in the Wild, 2026. https://openreview.net/forum?id=LBt5eX6OKx

[3] H. Wang, C. M. Poskitt and J. Sun, “AgentSpec: Customizable Runtime Enforcement for Safe and Reliable LLM Agents,” ICSE, 2026. doi: 10.48550/arXiv.2503.18666.

[4] T. Shi et al., “Progent: Securing AI Agents with Privilege Control,” arXiv, 2025. doi: 10.48550/arXiv.2504.11703.

[5] OWASP GenAI Security Project, “LLM06:2025 Excessive Agency,” 2025. https://genai.owasp.org/llmrisk/llm062025-excessive-agency/

[6] J. W. Cutler et al., “Cedar: A New Language for Expressive, Fast, Safe, and Analyzable Authorization,” Proc. ACM Program. Lang., vol. 8, OOPSLA1, pp. 670–697, 2024. doi: 10.1145/3649835.

[7] L. Sha, “Using Simplicity to Control Complexity,” IEEE Software, vol. 18, no. 4, pp. 20–28, 2001. doi: 10.1109/MS.2001.936213.

[8] Y. Chen et al., “AIOpsLab: A Holistic Framework to Evaluate AI Agents for Enabling Autonomous Clouds,” MLSys, 2025. doi: 10.48550/arXiv.2501.06706.

[9] S. Jha et al., “ITBench: Evaluating AI Agents across Diverse Real-World IT Automation Tasks,” ICML, PMLR 267, pp. 27134–27197, 2025. https://proceedings.mlr.press/v267/jha25a.html

[10] D. K. Jain, “SAFE-IR: Evidence-Constrained Authorization for Agentic Incident Recovery,” arXiv:2612.05996v1, 2026.

[11] D. K. Jain, “SAFE-IR: Synthetic Feasibility Study, version 0.1.0 (evidence package),” dataset, Zenodo, 2026. doi: 10.5281/zenodo.24206339.

[12] D. K. Jain, “SAFE-IR v0.2.0 live-lab evaluation evidence,” dataset, Zenodo, 2026. doi: 10.5281/zenodo.24373944.

[13] D. K. Jain, “SAFE-IR v0.3.0 — Evidence-Constrained Authorization for Agentic Incident Recovery,” software, Zenodo, 2026. doi: 10.5281/zenodo.25336910.

[14] D. K. Jain, “SAFE-IR v0.3.0 — Experimental Evidence for Evidence-Constrained Authorization in Agentic Incident Recovery,” dataset, Zenodo, 2026. doi: 10.5281/zenodo.25338071.